\documentclass[11pt,a4paper]{article}

\usepackage[hmargin=1.9cm,vmargin=2.2cm]{geometry}
\usepackage{authblk}

\usepackage{mathtools}
\usepackage{graphicx}
\usepackage{framed}
\usepackage{bm}
\usepackage{amsmath}
\usepackage{amssymb}
\usepackage[compress, sort, numbers]{natbib}
\usepackage{hyperref}
\usepackage{float}

\renewcommand{\Re}{\operatorname{Re}}
\renewcommand{\Im}{\operatorname{Im}}

\newcommand{\of}[1]{\mathopen{}\left(#1\mathopen{}\right)}
\newcommand{\off}[1]{\mathopen{}\left[#1\mathopen{}\right]}
\newcommand{\offf}[1]{\mathopen{}\left\{#1\mathopen{}\right\}}

\usepackage{booktabs}
\usepackage{xcolor}

\begin{document}

\title{Fingerprints of local-fields in the two-dimensional four-wave mixing spectra of exciton-trion systems}

\author[1]{Aidan Roeters-Van Lennep\thanks{Corresponding author: \href{mailto:roetersa@tcd.ie}{roetersa@tcd.ie}. ORCID: \href{https://orcid.org/0009-0005-6261-8484}{0009-0005-6261-8484}}}
\author[1]{Ortwin Hess\thanks{ORCID: \href{https://orcid.org/0000-0002-6024-0677}{0000-0002-6024-0677}}}
\affil[1]{Quantum Nanophotonics group, Trinity College Dublin, Ireland.}
\date{}

\maketitle

\begin{abstract}
Two-dimensional four-wave-mixing spectra of doped monolayer transition-metal dichalcogenides contain rich exciton-trion features, including strong peak-intensity redistribution and, in some cases, spectral structures not captured by the ordinary optical Bloch equations. We develop an analytical V-system model to describe the two optically active exciton-trion resonances, including local field interactions, and derive its two-pulse 2D FWM response. In the weak-local-field limit, the model yields closed-form expressions showing that diagonal and off-diagonal peaks are selectively enhanced by self- and cross-local-field parameters through excitation-induced energy shifts and dephasings. Beyond this limit, we show that the same effects generate a Bessel-function hierarchy of coherent higher-order satellite features at frequencies set by the energy splitting of the two resonances. We further include correlated inhomogeneous broadening and demonstrate that disorder impacts the visibility, tilt, and eccentricity of the local-field-induced features. The results establish practical criteria for diagnosing local-field-driven dynamics: intensity redistribution should be accompanied by correlated shifts, linewidth changes, and, in sufficiently clean samples, harmonic satellites. 
\end{abstract}


\section{\label{sec:intro} Introduction}
Within the last decade, monolayer transition-metal dichalcogenides (TMDCs) have drawn considerable interest due to their robust and highly tunable optoelectronic properties \cite{Hu2018-kd,Wang2012-ne}. Due to strong carrier Coulomb interaction, at room temperature their optical response is dominated by excitons (electron-hole pairs) \cite{Wang2018-cs,Chernikov2014-on} and, upon electrical gating or chemical doping, they exhibit new spectral signatures attributed to charged excitonic complexes called trions \cite{Mak2013-ea,Zhumagolav2024-gb}. 

Because the spectral weight of excitons and trions can be readily tuned, these materials serve as excellent platforms for emerging valleytronic and quantum optoelectronic applications, and realizing such technologies relies heavily on exploiting the remarkably long-lasting coherence times of these systems \cite{Schaibley2016-tj,Zhang2022-dv}. However, coherent optical control in TMDCs is complicated by a cohort of many-body effects. To untangle the underlying coupling, dephasing, broadening, and many-body nonlinearities of these complexes, coherent spectroscopies like four-wave mixing (FWM) are routinely employed \cite{Hao2017-gr,Conway2022-sd,Jakubczyk2016-oc}. 

In their corresponding theoretical descriptions, the standard optical Bloch equations (OBE) provide a useful baseline for interpreting FWM signals, although they are well known to be incomplete \cite{Stafford1990-it,Leo1990-mu,Wegener1990-du,Mayer1994-jv}. These limitations were made evident by more recent works on MoSe$_{2}$, revealing intensity variations and spectral structures, not captured by the OBE \cite{Rodek2023-ef}. To address this gap, local-field models provide a natural phenomenological extension, which while having been derived microscopically for neutral excitations \cite{Victor1995-uo} -- we adopt this model by analogy. 
 Although local-fields have been studied in time-domain FWM and pump-probe contexts \cite{Boule2020-zt,Hahn2021-bb,Rodek2021-bc}, their detailed fingerprints on 2D FWM spectra have not been systematically studied.

Here, we derive the 2D FWM spectra of the V-system subject to local-fields and identify which spectral features are necessary consequences of a local-field interpretation. The principal resonances of the V-system may refer to several optical phenomena in monolayer TMDCs \cite{Hao2016-tl, Moody2017-sd}. Although we parameterise here based on an exciton-trion system, the results we derive are not limited to specifically these excitations. However, we do not claim it is a complete model, where exciton-polaron, Fermi-sea, biexcitonic valley, and spin effects may also be relevant \cite{Cong2023-ep, Steinhoff2018-bx}. 

This manuscript is organised as follows. In section \ref{sec:theory}, we introduce the theoretical framework, detailing the standard V-system, its modification via local-fields, and the analytical derivation of the FWM response to a sequence of ultra-short optical pulses. In Section \ref{sec:results} we examine the resulting 2D spectra. Beginning with the weak-local-field limit to demonstrate the selective enhancement of peak intensities, we then generalise the solution to arbitrary local-field strengths, revealing the emergence of higher-order harmonic satellites. Subsequently, we incorporate correlated inhomogeneous broadening to evaluate its impact on the visibility and structure of these features. Finally, Section \ref{sec:conclusions} summarises our findings and establishes practical criteria for distinguishing local-field driven dynamics in experiments.

\section{\label{sec:theory} Theory}

\subsection{\label{sec:model} Bare V-system}

In bra-ket notation, the optical Bloch equations for the V-system can be derived from the following Hamiltonian:
\begin{align}
\label{eq:hamiltonian}
H=\sum_{s=0}^{2}\hbar\omega_{0s} \lvert s\rangle\langle s\rvert-\pmb{E}(t)\cdot\pmb{P},
\end{align}
where the basis vectors $\lvert s\rangle$ represent the eigenstates of the unperturbed system, with corresponding eigenenergies $\hbar\omega_{0s}$, while the second term dictates the interaction with an external classical electric field, assumed to be spatially slowly varying with respect to the system under the dipole approximation \cite{Cohen-Tannoudji1998-vk}. The polarisation operator \(\pmb{P}\) projects the relevant dynamics of this field into the system, and hence also defines the optical selection rules. For the V-system it is described via:
\begin{align}
	\label{eq:polarisation}
	\pmb{P}=\sum_{s=1}^{2}\of{\pmb{\mu}_{0s}\lvert s\rangle\langle 0\rvert+\text{H.C.}}
\end{align}
where \(\pmb{\mu}_{0s}\), sometimes referred to as dipole matrix elements, couples the excited states $\lvert 1\rangle$ and $\lvert 2\rangle$ to the ground state $\lvert 0\rangle$. The state of the system, which we write as a density matrix of coherences $p$ and occupations $n$:
\begin{align}
&\rho = \begin{pmatrix}
n_0 & p_{01}^* & p_{02}^* \\
p_{01} & n_1 & p_{12}^* \\
p_{02} & p_{12} & n_2 
\end{pmatrix}
\end{align}
is governed by the Schroedinger equation, supplemented by phenomenological relaxation:
\begin{align}
\dot{\rho} &= -\frac{i}{\hbar}[H,\rho]-\Gamma\circ\rho+\of{\Gamma_1 n_1 + \Gamma_2 n_2}\lvert 0\rangle\langle 0\rvert,
\end{align}
where we have defined: 
\begin{align}
\Gamma := \begin{pmatrix}
0 & \beta_{01} & \beta_{02} \\
\beta_{01} & \Gamma_1 & \beta_{12} \\
\beta_{02} & \beta_{12} & \Gamma_2 
\end{pmatrix},
\end{align}
whose Hadamard product $\circ$, encodes the lifetime of the optical excitation through an element-wise exponential decay, while the latter projector ensures the conservation of probability, i.e. $\operatorname{Tr}(\rho)=1$. The equations of motion governing each quantity as a result of this description are given by:
\begin{subequations}
    \label{eq:schroedinger}
    \begin{align}
        \dot{n}_{1} &= 2\Im\of{\Omega_{01}^*p_{01}}-\Gamma_{1}n_{1},\\
        \dot{n}_{2} &= 2\Im\of{\Omega_{02}^*p_{02}}-\Gamma_{2}n_{2},\\
        \dot{p}_{01} &= -i\off{\Omega_{02}p_{12}^*+\omega_{01}p_{01}-\Omega_{01}\of{1-n_{2}-2n_{1}}}-\beta_{01}p_{01},\\
        \dot{p}_{02} &= -i\off{\Omega_{01}p_{12}+\omega_{02}p_{02}-\Omega_{02}\of{1-2n_{2}-n_{1}}}-\beta_{02}p_{02},\\
        \dot{p}_{12} &= -i\of{\omega_{12} p_{12}+\Omega_{01}^*p_{02}-\Omega_{02}p_{01}^*}-\beta_{12} p_{12},
    \end{align}
\end{subequations}
where we have further defined the energy splitting and Rabi \cite{Scully1997-qo} frequencies:
\begin{subequations}
    \begin{align}
        \hbar\omega_{12} &:= \hbar\of{\omega_{02}-\omega_{01}},\\
        \Omega_{0s} &:= \dfrac{1}{\hbar}\mathbf{E}(t)\cdot\pmb{\mu}_{0s},
    \end{align}
\end{subequations}
respectively.

\subsection{Incorporation of excitation-induced effects via local-fields}
\begin{figure}
	\begin{framed}
	\centering
	\includegraphics[width=0.5\linewidth]{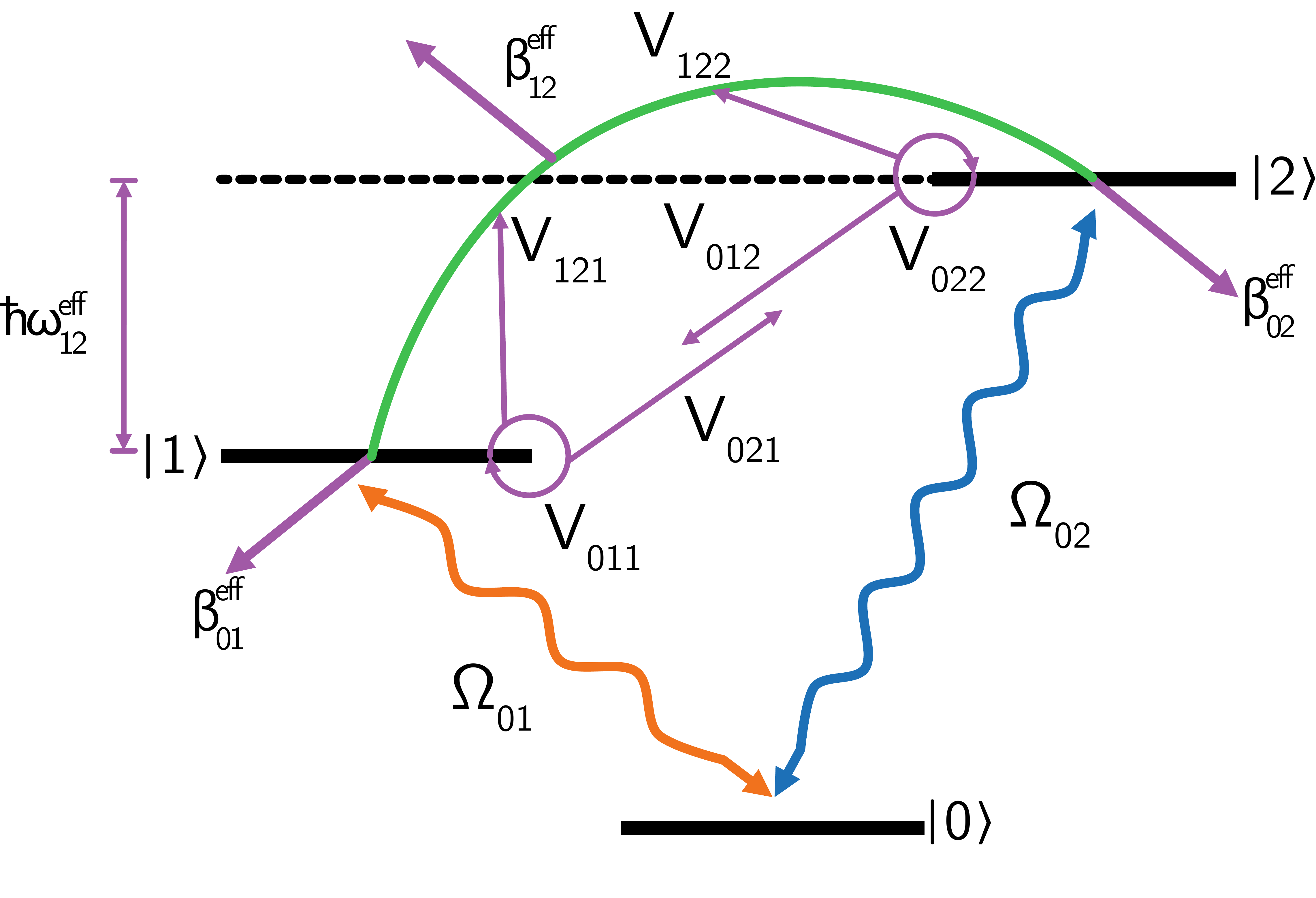}
	\caption{\label{fig:system} System schematic for the local-field-modified V-system. The optical field, encapsulated by the Rabi frequencies $\Omega_{0s}$, drives the system into excitation. The six local-fields $V_{rsk}$ are produced by the occupations of the two excited states $\lvert 1\rangle$ and $\lvert 2\rangle$, subsequently impacting the decoherence rates $\beta_{rs}$ and transition energies $\omega_{rs}$ of the system.}
	\end{framed}
\end{figure}

In the local-field phenomenology, one now additionally couples the dynamics of the excited-state occupations, $n$, to the coherences, $p$, via a local-field parameter $V$.  For systems without resident carrier, this modification has been interpreted as an approximate treatment of the Coulomb coupling between excitons and the scattering states of two unbound pairs \cite{Victor1995-uo}. Only expected to hold in the weak-excitation, or $\chi^{(3)}$ regime, and the modification takes the form of a mapping \cite{H_Kwong2005-uv}:
\begin{align}
	\dot{p}_{rs}=\left.\dot{p}_{rs}\right|_{\text{OBE}}-\sum_{k,l}V_{rksl}n_{k}p_{rl},
\end{align}
where $\left.\dot{p}_{rs}\right|_{\text{OBE}}$ denotes the right-hand side of Eq.~\eqref{eq:schroedinger} and $V_{rksl}$ are our local-field parameters. Because the time dependence of $n_k$ prevents one from determining a closed-form expression for the free-evolution of the system, which we elaborate in App. \ref{app:a}, we make a restriction by enforcing that the modification does not cross-couple the coherences:
\begin{align}
	\label{eq:localfields}
	\dot{p}_{rs}=\left.\dot{p}_{rs}\right|_{\text{OBE}}-p_{rs}\sum_{k}V_{rks}n_{k}.
\end{align}
For $V_{rks}\in\mathbb{C}$, this results in a mapping of the transition energies and dephasing rates to new effective quantities, encapsulated by:
\begin{align}
\label{eq:effomega}
\begin{pmatrix} \omega_{rs} \\ \beta_{rs} \end{pmatrix}
\mapsto
\begin{pmatrix} \omega_{rs} \\ \beta_{rs} \end{pmatrix}
+
\begin{pmatrix}
\Im(V_{r1s}) & \Im(V_{r2s}) \\
\Re(V_{r1s}) & \Re(V_{r2s})
\end{pmatrix}
\begin{pmatrix} n_{1} \\ n_{2} \end{pmatrix} := \begin{pmatrix} \omega_{rs}^\text{eff} \\ \beta_{rs}^\text{eff} \end{pmatrix}.
\end{align}
Because this allows for the possibility that $\omega_{12}^\text{eff}\neq \omega_{02}^\text{eff}-\omega_{01}^\text{eff}$, i.e.\ that the coherence $p_{12}$ does not oscillate with a frequency defined by the energy splitting, something which would need to be verified through measurements which cross-reference the measured energy difference with the frequency of quantum beats \cite{Rodek2023-ef}, we further impose that:
\begin{align}
\label{eq:diffcondition}
\Im(V_{1k2})=\Im(V_{0k2})- \Im(V_{0k1}).
\end{align}
This also has the added benefit of allowing one to interpret these modifications as resulting from a new master equation. They result in a state-dependent time evolution:
\begin{align}
\dot{\rho}=-\frac{i}{\hbar}[H(\rho),\rho]-\Gamma(\rho)\circ\rho+\of{\Gamma_1 n_1 + \Gamma_2 n_2}\lvert 0\rangle\langle 0\rvert,
\end{align}
such that the dissipative term absorbs $\Re(V_{rks})$, leading to the modified decoherence rates, while the Hamiltonian absorbs $\Im(V_{rks})$ leading to modified transition energies. 
As illustrated in Fig. \ref{fig:system}, six newly introduced local-fields now govern the dynamics of the system through these modified quantities. A critical distinction whose purpose will be made clear later, is that the local-fields $V_{0ss}$, which couple each coherence $p_{0s}$, to their own occupation $n_{s}$, we refer to as the self-local-fields. Conversely, local-fields $V_{0sk\neq s}$, which couple each coherence to the other occupation, we call the cross-local-fields.

\subsection{\label{sec:signal} Optical excitation and description of four-wave mixing}
In interferometric-heterodyne-based FWM \cite{Poltavtsev2018-qc,Borri2001-tl,Langbein2007-cs}, the optical excitation involves a train of two or three spatially collinear laser pulses which differ in their optical phase. While typical laser pulse durations are on the order of 50-100 fs, the near-resonant coherent dynamics of excitonic complexes in monolayer TMDCs evolve on the order of picoseconds \cite{Moody2015, Jakubczyk2016-oc}. A conventional treatment of these equations of motion is by describing the action of a pulse within the ultra-short pulse approximation \cite{Hahn2021-bb,Axt2005-so}. The density matrix directly before and after the \((j)\)-th pulse, \(\rho_{[(j),-]}\) and \(\rho_{[(j),+]}\) respectively, are related via a unitary transformation:
\begin{align}
	\label{eq:unitary}
	\rho_{[(j),+]}=e^{iQ_{(j)}}\rho_{[(j),-]} e^{-iQ_{(j)}}.
\end{align}
$Q_{(j)}$ is characterised by the optical selection rules, which for the V-system is given by:
\begin{align}
	Q_{(j)} :=
		\begin{pmatrix}
		0 & \frac{\theta_{01(j)}}{2}e^{-i\phi_{(j)}} & \frac{\theta_{02(j)}}{2}e^{-i\phi_{(j)}} \\
		\frac{\theta_{01(j)}}{2}e^{i\phi_{(j)}} & 0 & 0 \\
		\frac{\theta_{02(j)}}{2}e^{i\phi_{(j)}} & 0 & 0
	\end{pmatrix},
\end{align}
where the quantity $\theta_{0s(j)}=\int_{-\infty}^{\infty}\left\lvert\Omega_{0s(j)}\right\rvert\text{d}t$, defined as the pulse area, is proportional to the area under the envelope of the electric field and $\phi_{(j)}$ is its carrier-envelope phase as obtained in the rotating wave approximation. A necessary requirement of the ultra-short pulse approximation is that the fastest possible time-scale of the system, determined by the largest detuning, is significantly longer than the duration of the pulse \cite{Groll2025-ep}. Hence this analysis is restricted to only those cases where the laser spectrum is sufficiently broad enough to cover both transitions, or excitations can be selectively driven. For a Gaussian pulse, this requirement reads as the FWHM of the laser pulse, $\sigma_\text{laser}$, needing $\sigma_\text{laser}\ll \lvert\omega_\text{laser}-\omega_{0s}^\text{eff}\rvert^{-1}$.
Using this explicit construction for the action of a pulse, we can analytically derive the dynamics of the system for a sequence of pulses by successively applying the solution to Eq. \eqref{eq:unitary} (provided in App. \ref{app:d}), in conjunction with equations of motion for the free evolution, which are obtained from Eq. \eqref{eq:schroedinger} when setting $\Omega_{0s}=0$. 

The FWM signal after a pulse train is acquired by phase-filtering the resulting quantum-mechanical polarisation, $\langle\pmb{P}\rangle$, with respect to a FWM phase, $\phi^\text{FWM}$ \cite{Groll2025-ep}:
\begin{align}
	\label{eq:phasefilter}
	\langle \pmb{P}\rangle^{\text{FWM}}=\frac{1}{(2\pi)^j} \sum_{s=1}^{2}\pmb{\mu}_{0s}\int^{2\pi}_0 p_{0s} e^{-i\phi^{\text{FWM}}}\text{d}\phi_{(1)}\ldots\text{d}\phi_{(j)}= \sum_{s=1}^{2}\pmb{\mu}_{0s}p_{0s}^\text{FWM},
\end{align}
which for the two-pulse (2P) procedure, is defined by $\phi^{\text{FWM}}:=2\phi_{(2)}-\phi_{(1)}$, and for a three-pulse (3P) procedure, by $\phi^{\text{FWM}}:=\phi_{(3)}+\phi_{(2)}-\phi_{(1)}$.
Subsequently, the 2D FWM spectrum, which provides immediate access to information about the coupling of different transitions and distinguishes between different kinds of spectral broadening \cite{Moody2017-sd}, we obtain by first Fourier-transforming with respect to $t$:
\begin{align}
	\label{eq:tFT}
	s^{\text{FWM}}_{0s}(\omega_t)=\int_{-\infty}^{\infty}p_{0s}^{\text{FWM}}e^{i\omega_t t}\text{d}t,
\end{align}
and then transforming with respect to one of the pulse delays, $\tau_{(12)}$ or $\tau_{(23)}$:
\begin{align}
	\label{eq:tauFT}
	s^{\text{2DFWM}}_{0s}(\omega_{(ij)},\omega_t)=\int_{-\infty}^{\infty}s^{\text{FWM}}_{0s}(\omega_t)e^{\pm i\omega_{(ij)}\tau_{(ij)}}\text{d}\tau_{(ij)},
\end{align}
where the sign is determined by convention. 
\section{\label{sec:results} Results}

\subsection{\label{sec:weaklocal} 2P 2D FWM in the weak-local-field regime}

\begin{figure}[htbp!]
	\begin{framed}
	\centering
	\includegraphics[width=0.7\linewidth]{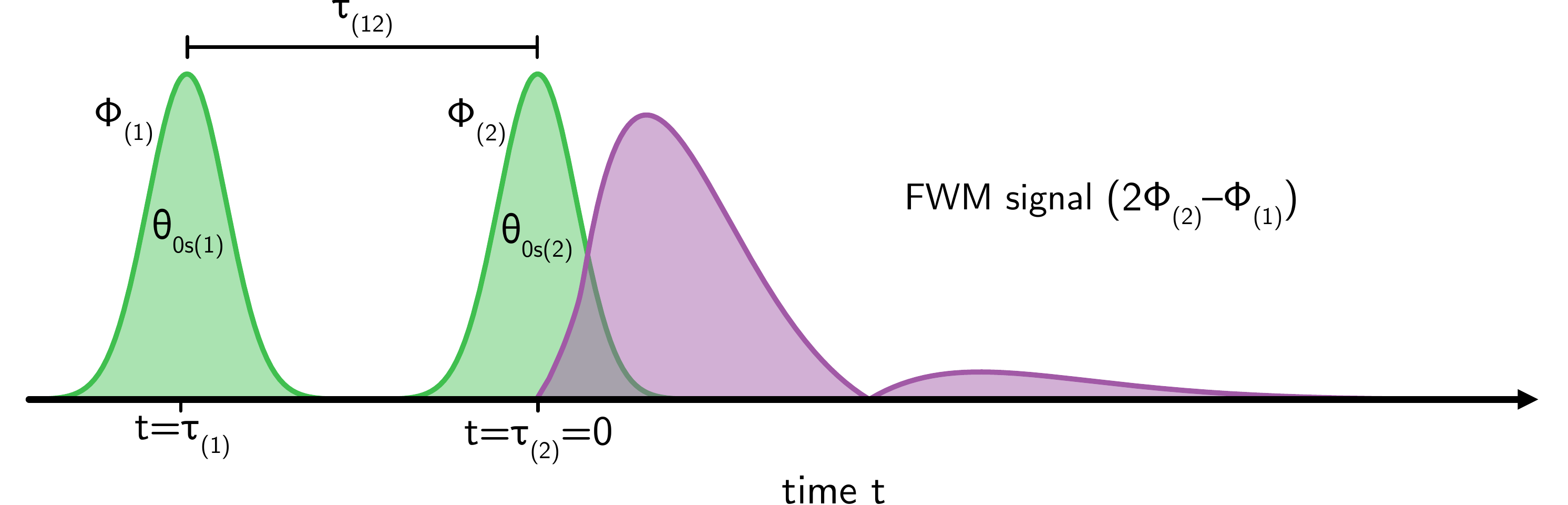}
	\caption{\label{fig:seq} Scheme of the 2P FWM scheme where the FWM signal is retrieved after excitation by two pulses of pulse area $\theta_{0s(j)}$ and phase $\phi_{(j)}$.}
	\end{framed}
\end{figure}

We describe the two-pulse FWM procedure outlined in Fig. \ref{fig:seq}. This also approximates the three-pulse procedure when the delay between the second and third pulse $\tau_{(23)}$ is sufficiently short and both pulses are identical, which is equivalent to applying Eq. \eqref{eq:unitary} twice. Because we operate in the weak-excitation, $\chi^{(3)}$ regime, we restrict the response to orders of $\theta$ not exceeding $\theta^{3}$ \cite{Wegener1990-du}. It is simultaneously where a local-field description is expected to apply, and is also the minimum order needed to describe FWM. In addition, because the coherence time is generally much shorter than the excitation lifetime \cite{Rodek2023-ef,Jakubczyk2016-oc} we assume that $\beta_{0s}\gg\Gamma_{s}$. 
The excited-state occupations $n_{k|t}$, where the subscript $(|)$ denotes the evaluation of that quantity during the period $t$, separates into a phase-dependent component, $\prescript{\Delta\phi_{(12)}}{}n_{k|t}$, and a phase-independent component, $\prescript{0}{}n_{k|t}$. Consequently, during $t$, the effective transition energies and dephasing rates from Eq. \eqref{eq:effomega}, must be redefined to encapsulate only the phase-independent effects:
\begin{align}
\begin{pmatrix} \omega_{rs|t}^\text{eff} \\ \beta_{rs|t}^\text{eff} \end{pmatrix} := \begin{pmatrix} \omega_{rs} \\ \beta_{rs} \end{pmatrix} + \begin{pmatrix} \Im(V_{r1s}) & \Im(V_{r2s}) \\ \Re(V_{r1s}) & \Re(V_{r2s}) \end{pmatrix} \begin{pmatrix} \prescript{0}{}n_{1|t} \\ \prescript{0}{}n_{2|t} \end{pmatrix}.
\end{align}
The remaining phase-dependent component, $\prescript{\Delta\phi_{(12)}}{}n_{k|t}$, integrates over this period to produce a nonlinear phase accumulation in the coherences, leading to a non-trivial FWM response. Treating the local-fields perturbatively, this phase accumulation yields the following description of the FWM signal:
\begin{align}
	\label{eq:WeakLF}
	\langle \pmb{P}\rangle^{\text{FWM}}=p^{\text{FWM}}\approx\sum_{s\in\{1,2\}}\pmb{\mu}_{0s}\of{p^{\text{FWM}}_{s,\text{LF}}-ip^{\text{FWM}}_{s,\text{Norm}}},
\end{align}
where:
\begin{subequations}
	\begin{align}
		p^{\text{FWM}}_{s,\text{Norm}}&=\frac{1}{2^3}\theta_{0s(2)}\of{\theta_{02(2)}\theta_{02(1)}e^{\of{i\omega_{02|(12)}^\text{eff}-\beta_{02|(12)}^\text{eff}}\tau_{(12)}}+\theta_{01(2)}\theta_{01(1)}e^{\of{i\omega_{01|(12)}^\text{eff}-\beta_{01|(12)}^\text{eff}}\tau_{(12)}}}\nonumber \\
		&\times e^{\of{- i\omega_{0s|t}^\text{eff}-\beta_{0s|t}^\text{eff}}t},\\
		p^{\text{FWM}}_{s,\text{LF}}&=\frac{1}{2^3}\theta_{0s(2)} t\of{\theta_{02(2)}\theta_{02(1)}V_{02s}e^{\of{i\omega_{02|(12)}^\text{eff}-\beta_{02|(12)}^\text{eff}}\tau_{(12)}}+\theta_{01(2)}\theta_{01(1)}V_{01s}e^{\of{i\omega_{01|(12)}^\text{eff}-\beta_{01|(12)}^\text{eff}}\tau_{(12)}}}\nonumber \\
		&\times e^{\of{- i\omega_{0s|t}^\text{eff}-\beta_{0s|t}^\text{eff}}t}.
	\end{align}
\end{subequations}
The contribution containing the "Norm" subscript denotes the fact that in the absence of local-fields this would be the only contributing term, while "LF" is the contribution which comes from the local-fields. The only difference between these two contributions is the additional $Vt$ dependence of the local-field term. Correspondingly, their 2D spectra are given by:
\begin{subequations}
	\begin{align}
		s^{\text{2DFWM}}_{s,\text{Norm}}&=\frac{1}{2^3}\of{\frac{\theta_{02(2)}\theta_{02(1)}}{\beta_{02|(12)}^\text{eff} + i\of{\omega_{(12)}- \omega_{02|(12)}^\text{eff}}}+\frac{\theta_{01(2)}\theta_{01(1)}}{\beta_{01|(12)}^\text{eff}  + i\of{\omega_{(12)}- \omega_{01|(12)}^\text{eff} }}}\frac{\theta_{0s(2)}}{\off{\beta_{0s|t}^\text{eff} - i\of{\omega_t - \omega_{0s|t}^\text{eff}}}},\\
		s^{\text{2DFWM}}_{s,\text{LF}}&= \frac{1}{2^3}\of{\frac{V_{02s}\theta_{02(2)}\theta_{02(1)}}{\beta_{02|(12)}^\text{eff} + i\of{\omega_{(12)}- \omega_{02|(12)}^\text{eff}}}+\frac{V_{01s}\theta_{01(2)}\theta_{01(1)}}{\beta_{01|(12)}^\text{eff} + i\of{\omega_{(12)}- \omega_{01|(12)}^\text{eff} }}}\frac{\theta_{0s(2)}}{\off{\beta_{0s|t}^\text{eff} - i\of{\omega_t - \omega_{0s|t}^\text{eff}}}^2}.
	\end{align}
\end{subequations}
The two contributions, once summed over the index $s$, lead to a four-feature 2D spectrum which is characteristic of the V-system in the weak-excitation regime \cite{Groll2025-ep}. They spectrally superimpose with each other, albeit with different lineshapes in $\omega_{t}$, leading an asymmetric line-shape in that domain. For sufficiently separated features we can say that the magnitude of the feature located at each spectral co-ordinate $(\omega_{0s|t}^\text{eff},\omega_{0j|(12)}^\text{eff})$ is given by:
\begin{align}
\label{eq:approxpeak}
\frac{\theta_{0j(2)}\theta_{0j(1)}\theta_{0s(2)}}{2^3 \beta_{0j|(12)}^\text{eff} \of{\beta_{0s|t}^\text{eff}}^2} \sqrt{ \Re\of{V_{0js}}^2 + \of{\Im\of{V_{0js}}-\beta_{0s|t}^\text{eff}}^2 }.
\end{align}
Because the overall behaviour with pulse area and hence laser intensity remains identical, due to factoring out in the above expression \eqref{eq:approxpeak}, local-fields then provide a mechanism for intensity redistribution in the 2D spectrum without changing the topology of the V-system. 
\begin{figure}[H]
	\begin{framed}
	\centering
	\includegraphics[width=0.8\linewidth]{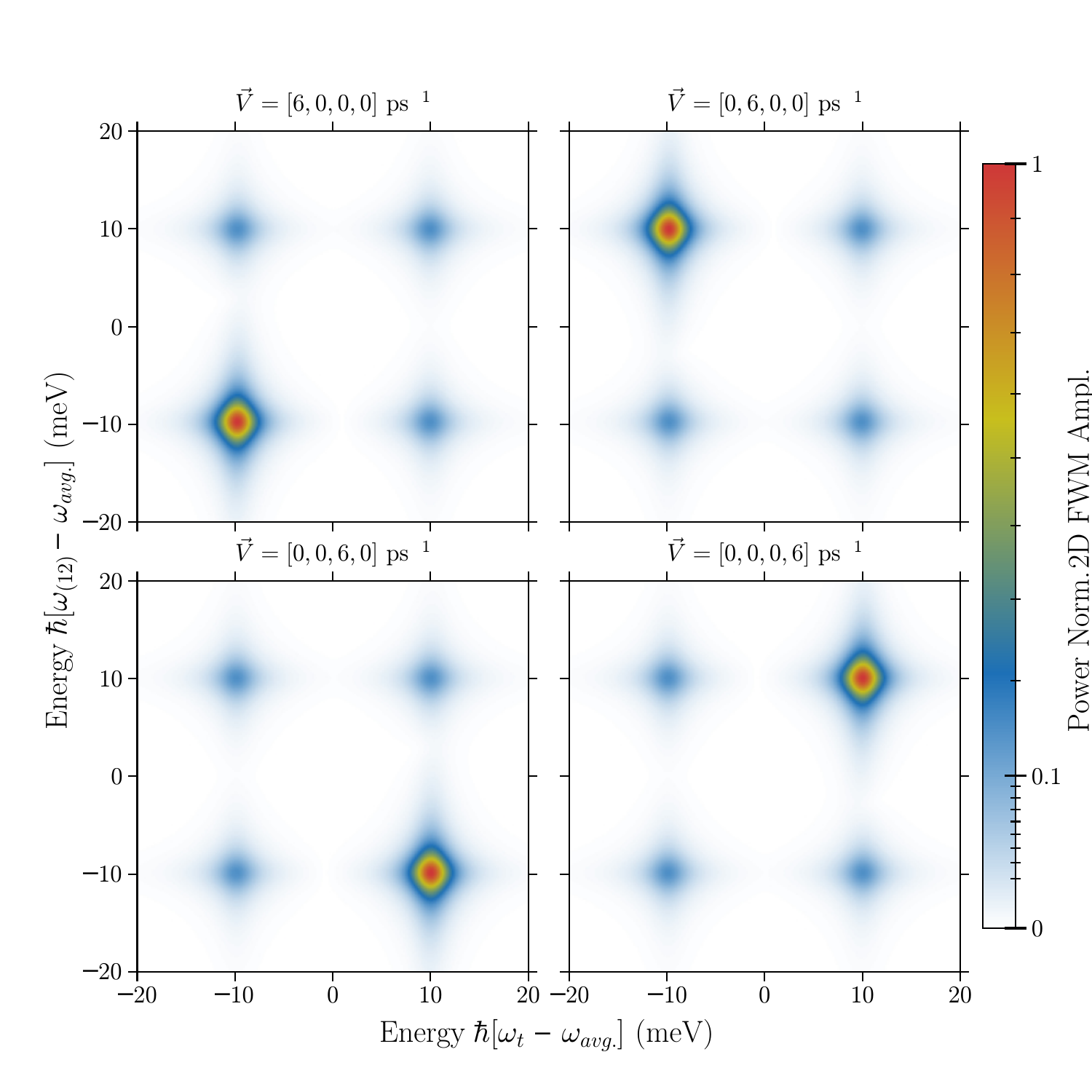}
	\caption{\label{fig:inten} Collection of 2P 2D FWM spectra in the weak-local-field limit, demonstrating the unique association between self- and cross-local-fields with the intensity of observed features. $\vec{V}=[V_{011},V_{021},V_{012},V_{022}]$.}
	\end{framed}
\end{figure}
As illustrated in Fig. \ref{fig:inten}, the diagonal spectral features become governed by the self-local-fields, and the off-diagonals by the cross-local-fields. In this context, the higher-energy transition at $\hbar\omega_{02}\approx 10$ meV would correspond to the exciton, while the lower energy $\hbar\omega_{01}\approx -10$ meV to the trion. The underlying ordinary OBE spectrum is reflected in the dimmer features, as the total signal is composed from a superposition of it and the local-field contribution. In this regard, we have taken our other parameters to be symmetric in order to properly highlight the local-field effect. Further details regarding the parameterisations can be found App. \ref{app:b}.

\begin{table}[htbp]
    \centering
    \begin{tabular}{llll}
        \toprule
        \textbf{Peak type} & \textbf{Emission freq.} & \textbf{Coherence freq.} & \textbf{Local-field} \\
        \midrule
         Trion on-diagonal & $\omega_{01|t}^\text{eff}$ & $\omega_{01|(12)}^\text{eff}$ & $V_{011}$ \\
        \addlinespace
         Trion off-diagonal & $\omega_{01|t}^\text{eff}$ &  $\omega_{02|(12)}^\text{eff}$ & $V_{021}$ \\
         \addlinespace  
          Exciton on-diagonal & $\omega_{02|t}^\text{eff}$ & $\omega_{02|(12)}^\text{eff}$ & $V_{022}$ \\
          \addlinespace 
        Exciton off-diagonal &  $\omega_{02|t}^\text{eff}$ &  $\omega_{01|(12)}^\text{eff}$ & $V_{012}$ \\
        \bottomrule
    \end{tabular}
    \caption{2P 2D FWM features and their associated intensity-varying local-field parameter in the weak-local-field regime where $\hbar\omega_{02}\approx 10$ meV and $\hbar\omega_{01}\approx -10$ meV.}\label{tab:associations}
\end{table}

For quick referencing, we also tabulate each feature and its associated local-field in Tab. \ref{tab:associations}.

\subsection{Generalised solution for arbitrary local-field strengths}
\begin{figure}[htbp!]
	\begin{framed}
	\centering
	\includegraphics[width=\linewidth]{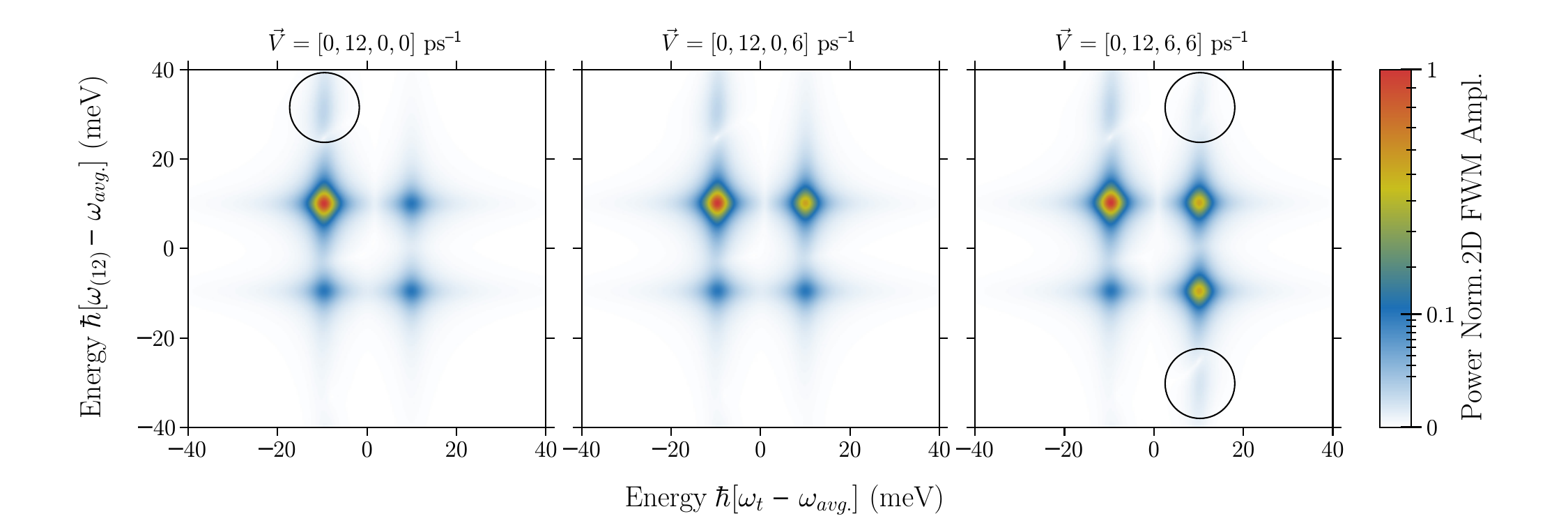}
	\caption{\label{fig:harmonics} 2P 2D FWM spectrum for increasing local-field strengths beyond the weak-local-field regime. $\vec{V}=[V_{011},V_{021},V_{012},V_{022}]$.}
	\end{framed}
\end{figure}

For arbitrary local-field strengths, similar to previous analyses \cite{Hahn2021-bb}, evaluating the effects of the phase accumulation in the coherences requires a Jacobi-Anger expansion \cite{Watson1995-bf}, leading to the appearance of the $n$-th-order Bessel functions $J_n$. The signal is then expressed by:
\begin{subequations}
	\label{eq:generalised}
	\begin{align}
		p^{\text{FWM}}_{s,\text{Norm}}&=J_0\of{\kappa_s}\frac{1}{2^3}\theta_{0s(2)}\of{\theta_{02(2)}\theta_{02(1)}e^{\of{i\omega_{02|(12)}^\text{eff}-\beta_{02|(12)}^\text{eff}}\tau_{(12)}}+\theta_{01(2)}\theta_{01(1)}e^{\of{i\omega_{01|(12)}^\text{eff}-\beta_{01|(12)}^\text{eff}}\tau_{(12)}}}\nonumber\\
		&\times e^{\of{- i\omega_{0s|t}^\text{eff}-\beta_{0s|t}^\text{eff}}t},\\
		p^{\text{FWM}}_{s,\text{LF}}&=\frac{1}{2}\off{\theta_{0s(2)}J_1\of{\kappa_s}e^{i\zeta_s}-i\theta_{0s(1)}e^{\of{-i\omega_{0s|(12)}^\text{eff}-\beta_{0s|(12)}^\text{eff}}\tau_{(12)}}J_2\of{\kappa_s}e^{i2\zeta_s}}\nonumber \\
		&\times e^{\of{- i\omega_{0s|t}^\text{eff}-\beta_{0s|t}^\text{eff}}t},
	\end{align}
\end{subequations}
having defined implicitly:
\begin{subequations}
\begin{align}
\kappa_s^2 &= A_s^2 + B_s^2  + 2A_sB_s\cos\of{\omega_{12|(12)}^\text{eff}\tau_{(12)}},\\
\kappa_s e^{i\zeta_s}&=A_s e^{i\omega_{02|(12)}^\text{eff}\tau_{(12)}}+B_s e^{i\omega_{01|(12)}^\text{eff}\tau_{(12)}},
\end{align}
\end{subequations}
where also:
\begin{subequations}
\label{eq:AB}
\begin{align}
A_s := \frac{1}{2}t\theta_{02(2)}\theta_{02(1)}V_{02s}e^{-\beta_{02|(12)}^\text{eff}\tau_{(12)}},\\
B_s := \frac{1}{2}t\theta_{01(2)}\theta_{01(1)}V_{01s}e^{-\beta_{01|(12)}^\text{eff}\tau_{(12)}}.
\end{align}
\end{subequations}
Alternatively, by using the following expansion \cite{Watson1995-bf}:
\begin{align}
\label{eq:spectralsplitting}
J_n\of{\kappa_s}e^{in\zeta_s} = e^{i n \omega_{01|(12)}^\text{eff}\tau_{(12)}} \sum_{m=-\infty}^{\infty}J_{n-m}\of{B_s}J_{m}\of{A_s}e^{im\omega_{12|(12)}^\text{eff}\tau_{(12)}},
\end{align}
it becomes clear that stronger local-fields result in new spectral features in the coherence spectrum. They occur at the spectral locations:
\begin{align}
\label{eq:higher}
\omega_{(12)} \approx \omega_{01|(12)}^\text{eff} + m\omega_{12|(12)}^\text{eff}\quad m\in\mathbb{Z},
\end{align}
i.e.\ as satellite features, which are separated by harmonics of the energy splitting. In the present context, these satellites predominantly arise from the "LF" contribution to the FWM polarisation. We demonstrate through Fig. \ref{fig:harmonics} that their appearance is contingent on the cross-local-fields being present. For stronger cross-local-fields, the $J_2$-th term may dominate, resulting in satellites which extend from only the off-diagonal features. At the intermediate field strengths, self-local-fields are not sufficient to produce new features, however, the introduction of again cross-fields leads to the $J_1$-th term dominating the response, leading to new near-symmetric satellites.
Stronger local fields therefore do not only change peak intensities. They generate a hierarchy of harmonic satellite features, giving a distinctive fingerprint of local-field-driven dynamics.

\subsection{\label{sec:broadening} Broadening and detectability of higher-order features}
Real FWM experiments distinguish between two kinds of spectral broadening, homogeneous and inhomogeneous. The former predominantly scales with temperature and external environmental conditions, which we encode through the phenomenological parameters, while the latter which we will incorporate momentarily, describes spectral broadening resulting from microscopic effects such as disorder, structural imperfections and material strain \cite{Moody2015, Jakubczyk2016-oc}. To get insight into how prevalent these higher-order features are at the homogeneous limit, we write in first order of the Bessel functions that the intensity of $m$-th-order features scale as:
\begin{align} 
\label{eq:intensity}
I^{n,m}_\text{s,LF} &\propto \binom{\lvert m\rvert+\lvert n-m\rvert}{\lvert m\rvert} \frac{\lvert V_{02s}\rvert^{\lvert m\rvert} \lvert V_{01s}\rvert^{\lvert n-m\rvert}}{\of{\beta_{0s|t}^\text{eff}}^{\lvert m\rvert+\lvert n-m\rvert+1}} \frac{1}{\lvert m\rvert\beta_{02|(12)}^\text{eff} + \lvert n-m\rvert\beta_{01|(12)}^\text{eff}+\delta_{n,2}\beta_{0s|(12)}^\text{eff}} , 
\end{align}
where $\delta_{i,j}$ is the Kronecker delta. The latter factor in Eq. \eqref{eq:intensity} describes the peak amplitude of a Lorentzian. This indicates that, in addition to the binomial scaling, that satellite features broaden at a rate that increases linearly with the order of $\lvert m\rvert$. 
\begin{figure}[htbp!]
	\begin{framed}
	\centering
	\includegraphics[width=\linewidth]{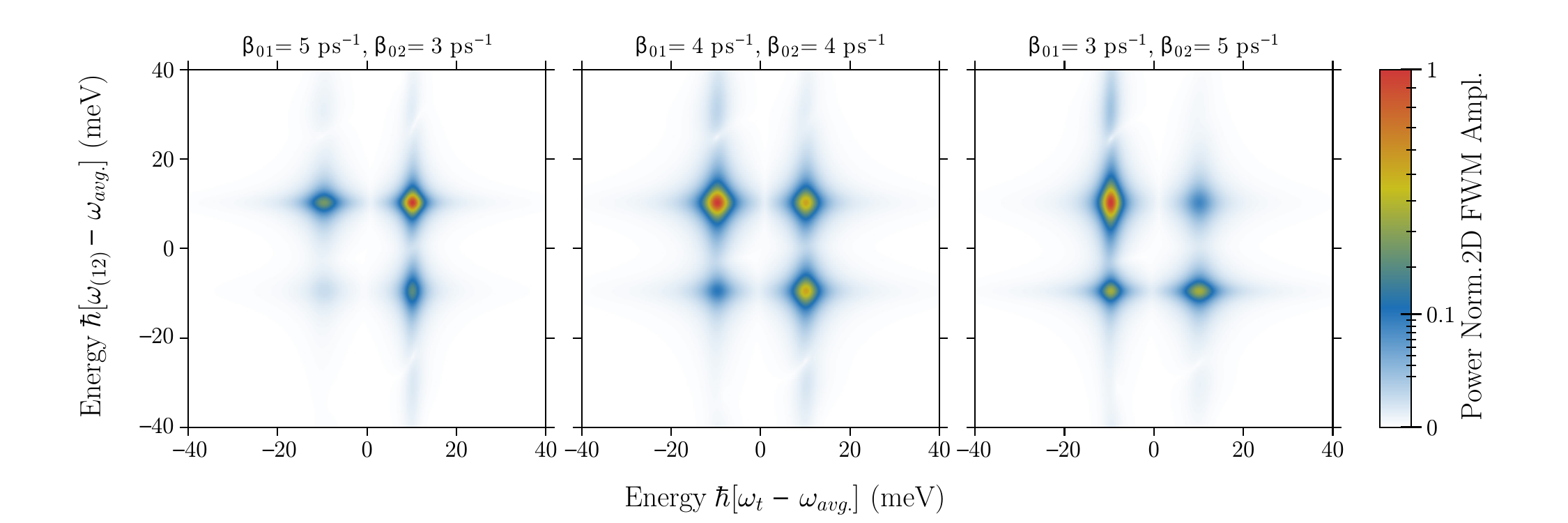}
	\caption{\label{fig:broadenedharmonics} 2P 2D FWM spectra for the exemplar local-field strengths $\vec{V}=[0,12,6,6]$ ps$^{-1}$, in which the decoherence rates are swept from a low-visibility to a high-visibility regime. $\vec{V}=[V_{011},V_{021},V_{012},V_{022}]$.}
	\end{framed}
\end{figure}
We illustrate the effects of this through Fig. \ref{fig:broadenedharmonics}, using the combined local-field parameters from Fig. \ref{fig:harmonics} as a baseline. Asymmetrically sweeping the decoherence rates from a high- to low-satellite-visibility regime reveals that even modest increases in these rates rapidly suppress satellite intensity, while leaving the central features intact.

To account for the effects of inhomogeneous broadening, which can be distinguished through phenomena such as photon echoes \cite{Boule2020-zt, Jakubczyk2016-oc} and the diagonal elongation of 2D spectral features \cite{Moody2017-sd, Moody2015}, we ensemble-average the macroscopic FWM polarization over a bivariate Gaussian distribution of transition frequencies \cite{Groll2025-ep}:
\begin{align}
\overline{p^\text{FWM}} = \int \text{d}\omega_{01}\text{d}\omega_{02} \, G(\omega_{01},\omega_{02}) \, p^\text{FWM}(\omega_{01},\omega_{02}),
\end{align}
where:
\begin{align}
&G(\omega_{01}, \omega_{02}) = \frac{1}{2\pi\sigma_1\sigma_2\sqrt{1-r^2}}\nonumber\\
&\times \exp\of{ -\frac{1}{2\of{1-r^2}} \off{ \frac{\of{\omega_{01}-\overline{\omega_{01}}}^2}{\sigma_1^2} - \frac{2r\of{\omega_{01}-\overline{\omega_{01}}}\of{\omega_{02}-\overline{\omega_{02}}}}{\sigma_1\sigma_2} + \frac{\of{\omega_{02}-\overline{\omega_{02}}}^2}{\sigma_2^2} } }.
\end{align}
Here $\sigma_1$ and $\sigma_2$ refer to the standard deviations of the individual Gaussian distributions, which have means $\overline{\omega_{01}}$ and $\overline{\omega_{02}}$ respectively, while $r$ describes a correlation between the two. Defining:
\begin{align}
\label{eq:diag}
D_s\of{\alpha, \eta} &:= \exp\of{ -\frac{1}{2} \off{ \of{\alpha\tau_{(12)} - \delta_{s,1}t}^2 \sigma_1^2 + \of{\eta\tau_{(12)} - \delta_{s,2}t}^2 \sigma_2^2} }\nonumber\\
&\quad \times \exp\of{-r \of{\alpha\tau_{(12)} - \delta_{s,1}t}\of{\eta\tau_{(12)} - \delta_{s,2}t} \sigma_1 \sigma_2 },
\end{align}
we obtain that:
\begin{subequations}
\begin{align}
\overline{p^{\text{FWM}}_{s,\text{Norm}}} ={} & \sum_{m=-\infty}^{\infty} J_m\of{A_s} J_{-m}\of{B_s}  e^{i m\overline{\omega_{12|(12)}^\text{eff}}\tau_{(12)}} e^{-\of{i\overline{\omega_{0s|t}^\text{eff}} + \beta_{0s|t}^\text{eff}}t} \nonumber \\
& \times\frac{\theta_{0s(2)}}{2^3}\Bigg[ \theta_{02(2)}\theta_{02(1)} e^{\of{i\overline{\omega_{02|(12)}^\text{eff}}-\beta_{0s|(12)}^\text{eff}}\tau_{(12)}} D_s\of{-m, m+1} \nonumber \\
& + \theta_{01(2)}\theta_{01(1)} e^{\of{i\overline{\omega_{01|(12)}^\text{eff}}-\beta_{0s|(12)}^\text{eff}}\tau_{(12)}} D_s\of{1-m, m} \Bigg], \\
\overline{p^{\text{FWM}}_{s,\text{LF}}} ={} & \sum_{m=-\infty}^{\infty} J_m\of{A_s}  e^{i m\overline{\omega_{12|(12)}^\text{eff}}\tau_{(12)}} e^{-\of{i\overline{\omega_{0s|t}^\text{eff}} + \beta_{0s|t}^\text{eff}}t} \nonumber \\
& \times \frac{1}{2}\Bigg[ \theta_{0s(2)}J_{1-m}\of{B_s}  e^{i\overline{\omega_{01|(12)}^\text{eff}}\tau_{(12)}} D_s\of{1-m, m} \nonumber \\
& -i\theta_{0s(1)}J_{2-m}\of{B_s}  e^{\off{i\of{2\overline{\omega_{01|(12)}^\text{eff}} - \overline{\omega_{0s|(12)}^\text{eff}}} - \beta_{0s|(12)}^\text{eff}}\tau_{(12)}} D_s\of{2-m-\delta_{s,1}, m-\delta_{s,2}} \Bigg].
\end{align}
\end{subequations}
Because our solution explicitly depends on the transition energies, the resulting equations strongly resemble those found before the ensemble averaging \eqref{eq:generalised} if one replaces them with their mean values, except for the inclusion of the "diagonal-broadening terms": $D_s(\alpha,\eta)$, which are related to the characteristic function of the Gaussian distribution \cite{Papoulis2002-pr}. Defining:
\begin{subequations}
\begin{align}
\mathcal{A}_s &:= \alpha^2\sigma_1^2 + \eta^2\sigma_2^2 + 2r\alpha\eta\sigma_1\sigma_2, \\
\mathcal{B}_s &:= \delta_{s,1}\sigma_1^2 + \delta_{s,2}\sigma_2^2 \\
\mathcal{C}_s &:= \alpha\delta_{s,1}\sigma_1^2 + \eta\delta_{s,2}\sigma_2^2 + r(\alpha\delta_{s,2} + \eta\delta_{s,1})\sigma_1\sigma_2,
\end{align}
\end{subequations}
the 2D spectrum of this diagonal-broadening term is given by:
\begin{align}
S_s \propto \exp\of{ -\frac{1}{2\of{\mathcal{A}_s\mathcal{B}_s - \mathcal{C}_s^2}} \off{ \mathcal{B}_s \omega_{(12)}^2 - 2\mathcal{C}_s \omega_{(12)} \omega_t + \mathcal{A}_s \omega_t^2 } }.
\end{align}
Assuming the distributions are not perfectly (anti)correlated, the contours of  $S_s$ define an ellipse. The orientation of this ellipse (relative to the $\omega_{(12)}$-axis) is given by:
\begin{align}
\tan\of{2\vartheta} = \frac{2\mathcal{C}_s}{\mathcal{A}_s - \mathcal{B}_s},
\end{align}
while its eccentricity is defined as:
\begin{align}
e := \sqrt{\frac{2\sqrt{\of{\mathcal{A}_s-\mathcal{B}_s}^2 + 4\mathcal{C}_s^2}}{\of{\mathcal{A}_s+\mathcal{B}_s} + \sqrt{\of{\mathcal{A}_s-\mathcal{B}_s}^2 + 4\mathcal{C}_s^2}}}.
\end{align}

Because $\alpha$ and $\eta$, the arguments of these broadening factors, depend here linearly on the order $m$, $\mathcal{A}_s\propto m^2$ and $\mathcal{C}_s\propto m$. As $\lvert m\rvert$ increases then, features at higher harmonics should exhibit larger tilts and also increases in eccentricity.

\begin{figure}[htbp!]
	\begin{framed}
	\centering
	\includegraphics[width=\linewidth]{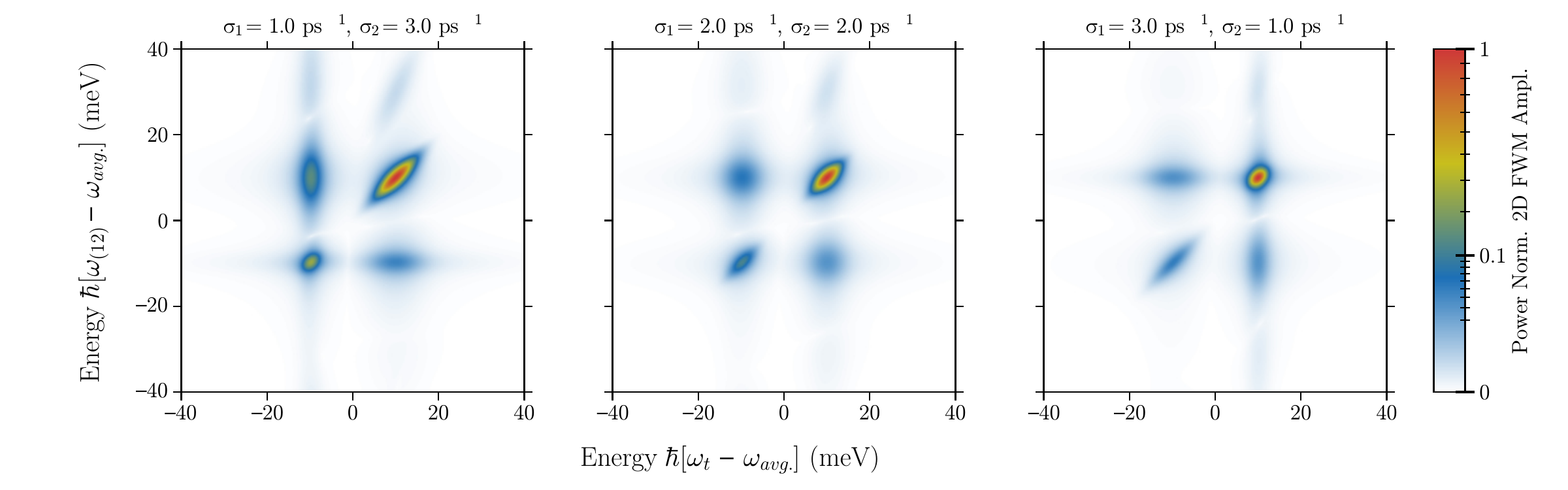}
	\caption{\label{fig:harminhom} 2P 2D FWM spectra for the exemplar local-field strengths $\vec{V}=[0,12,6,6]$ ps$^{-1}$, in which the standard deviations governing the distribution of energy levels are swept from a range of low visibility to high visibility. Uncorrelated distributions. $\vec{V}=[V_{011},V_{021},V_{012},V_{022}]$.}	
	\end{framed}
\end{figure}

Calculating the convolution with these new diagonal-broadening terms results in a fairly lengthy analytical description which requires, anyway, some numerical evaluation, so we instead demonstrate the effect of inhomogeneous broadening through Fig. \ref{fig:harminhom}. Asymmetrically sweeping the standard deviations of each uncorrelated distribution, we observe similar intensity losses analogous to the purely homogeneous case, with modest alterations, comparative to real gated TMDC experiments \cite{Rodek2023-ef}, resulting in significant changes in satellite visibility. Versions including correlated distributions may also be found in App. \ref{app:c}.

We conclude then that the absence of satellite features does not automatically rule out local-fields, as they can be sharply hidden by these structured broadening effects. Such satellites should only be expected to be found in sufficiently clean samples where both kinds of broadening are suppressed.  

\section{\label{sec:conclusions} Conclusions}
In this work, motivated by exciton-trion resonances in doped monolayer transition-metal dichalcogenides, we have derived the two-dimensional four-wave-mixing response of the V-system modified by local-fields. The model provides a minimal phenomenological description of two optically active transitions whose coherences are modified by population-dependent local fields. Within this framework, local fields act as excitation-induced shifts and, phenomenologically, as excitation-induced dephasings. In the weak-local-field limit, we obtained analytical expressions demonstrating that self- and cross-local-field parameters selectively enhance individual 2D features. This provides a simple mechanism by which local fields can redistribute spectral weight between diagonal and off-diagonal peaks without changing the basic topology of the spectrum.

This intensity redistribution is not an isolated effect. For stronger local fields, where the accumulated phase is no longer small, the population-induced nonlinear phase accumulation produces a Bessel-function hierarchy of higher-order spectral features. These satellite peaks occur at frequencies determined by the exciton-trion energy separation and require the presence of cross-local-fields associated with opposing excited-state occupations. Their observability is heavily affected by broadening: both inhomogeneous and homogeneous broadening suppress higher-order features, while inhomogeneous broadening additionally modifies the line-shapes to produce increasingly tilted and eccentric features at higher harmonic orders. As a result, the absence of visible satellites does not by itself rule out local fields in broadened samples, but the model predicts a structured pattern of suppression and distortion that can be tested by comparing samples with different linewidths and disorder levels.

More crucially, this establishes the criteria by which a local-field explanation is falsifiable. It predicts correlated changes in intensity, peak position, linewidth, and satellite structure. Local-fields can account for intensity redistribution only if the same spectra also exhibit these corresponding companion signatures. If intensity anomalies occur without them, local-fields alone are unlikely to be sufficient to explain the observations. 

While this work can be expanded upon by weakening key approximations---namely, the particular choice of local-field modification and the restriction to the ultra-short pulse approximation---the current framework yields only a possible explanation for the peak intensity redistribution found in the 2D FWM spectra of MoSe$_2$ \cite{Rodek2023-ef}. While the phenomenology has a microscopic basis for neutral excitations at third order in the field \cite{Victor1995-uo}, its application to exciton-trion systems, which involve a resident carrier, is by analogy, and the model neglects explicit momentum-dependent scattering dynamics, phase-space filling, valley-exchange interactions, and the complex dressing of excitons by a Fermi sea (exciton-polaron effects), indicating areas where a more detailed approach may be required.

\section*{Acknowledgments}
The authors thank Dr. Daniel Wigger for proposing this work and for many valuable discussions. This publication has emanated from research conducted with the financial support of Science Foundation Ireland under Grant
number: 18/RP/6236. The work was supported by RIT (Research IT, Trinity College Dublin). Computations were performed on the Boyle cluster maintained by the Trinity Centre for High Performance Computing. This cluster was funded through grants from the European Research Council and Science Foundation Ireland. For the purpose of Open Access, the author has applied a CC BY public copyright licence to any Author Accepted
Manuscript version arising from this submission.

\section*{Conflict of interest} 
The authors have no conflicts to disclose.

\section*{Data availability statement} 
The data that support the findings of this study are available from the corresponding authors upon reasonable request.

\bibliographystyle{unsrtnat}
\bibliography{references}

\appendix

\section{Analytical convergence of solutions}
\label{app:a}
Taking the local-field modification to be:
\begin{align}
\dot{p}_{rs}=\left.\dot{p}_{rs}\right|_{\text{OBE}}-\sum_{k,l}V_{rksl}n_{k}p_{rl},
\end{align}
the free evolution of the vector:
\begin{align}
\pmb{P} = (p_{01},p_{02},p_{12},p_{01}^*,p_{02}^*,p_{12}^*),
\end{align}
is governed by:
\begin{align}
\dot{\pmb{P}} = \pmb{M}(t) \pmb{P}(t),
\end{align}
where $\pmb{M}$ has its elements defined by:
\begin{align}
M_{rskl}(t) = -(\beta_{rs} + i\omega_{rs})\delta_{rk}\delta_{sl} - \delta_{rk}\sum_{a}V_{rasl}n_{a}e^{-\Gamma_a t}.
\end{align}
In general, the solution to such an equation is given by a Magnus expansion \cite{Blanes2009-me}:
\begin{align}
\pmb{P}(t) = \exp\left[\pmb{R}(t)\right] \pmb{P}(0),
\end{align}
where:
\begin{align}
\label{eq:magnus}
\pmb{R}(t):=\int_0^t \pmb{M}(t_1)\text{d}t_1 + \frac{1}{2}\int_0^t\int_0^{t_1} [\pmb{M}(t_1),\pmb{M}(t_2)]\text{d}t_2\text{d}t_1 \ldots
\end{align}
This commutator does not vanish for arbitrary parameter configurations, and hence the series may not always truncate to a closed-form expression. By restricting to the case where $\dot{p}_{rs}$ only depends on $p_{rs}$, we are able to express:
\begin{align}
\dot{p}_{rs} = f_{rs}(t) p_{rs}.
\end{align}
$\pmb{M}$ becomes diagonalised and hence the solution is given by:
\begin{align}
p_{rs}\of{t} = p_{rs}\of{0} \exp\of{ \int_{0}^{t} f_{rs}\of{\tau} \text{d}\tau }.
\end{align}

\section{Parameterisation concerns}
\label{app:b}
A contentious point is that in order to satisfy the ultra-short pulse limit one must have for a Gaussian pulse that:
\begin{align}
\sigma_\text{laser}\ll \lvert\omega_\text{laser}-\omega_{0s}^\text{eff}\rvert^{-1}.
\end{align}
If the pulse has a carrier frequency situated between the transitions, this means that $\lvert\omega_\text{laser}-\omega_{0s}^\text{eff}\rvert^{-1}\sim 67$ fs. A $50$ fs pulse then clearly fails to satisfy this constraint.  

Hence, in the following we have performed a full numerical evaluation of the equations of motion for a train of Gaussian pulses, by setting for our Rabi frequencies:
\begin{align}
\Omega_{0s}\of{t} &= \Omega_{0s(1)}\of{t+\tau_{12}}e^{-i\of{\omega_\text{laser} \of{t+\tau_{12}} - \phi_1}} + \Omega_{0s(2)}\of{t}e^{-i\of{\omega_\text{laser} t - \phi_2}} ,
\end{align}
where:
\begin{align}
\Omega_{0s(j)}\of{t'} = \frac{\theta_{0s(j)}}{\Delta\sqrt{2\pi}} \exp\off{-\frac{(t')^2}{2\Delta^2}} \text{ with }  \Delta = \frac{\tau_\text{pulse}}{2\sqrt{2\ln\of{2}}} .
\end{align}
describes the Gaussian envelope. These new parameters, and the parameters utilized for the analytical portion of this manuscript, are altogether specified in Tab. \ref{tab:fwm_parameters}. The upper half corresponds to those parameters necessary for the analytical description, while the lower half those additionally required for the numerical simulation.

\begin{figure}[htbp!]
	\begin{framed}
	\centering
	\includegraphics[width=\linewidth]{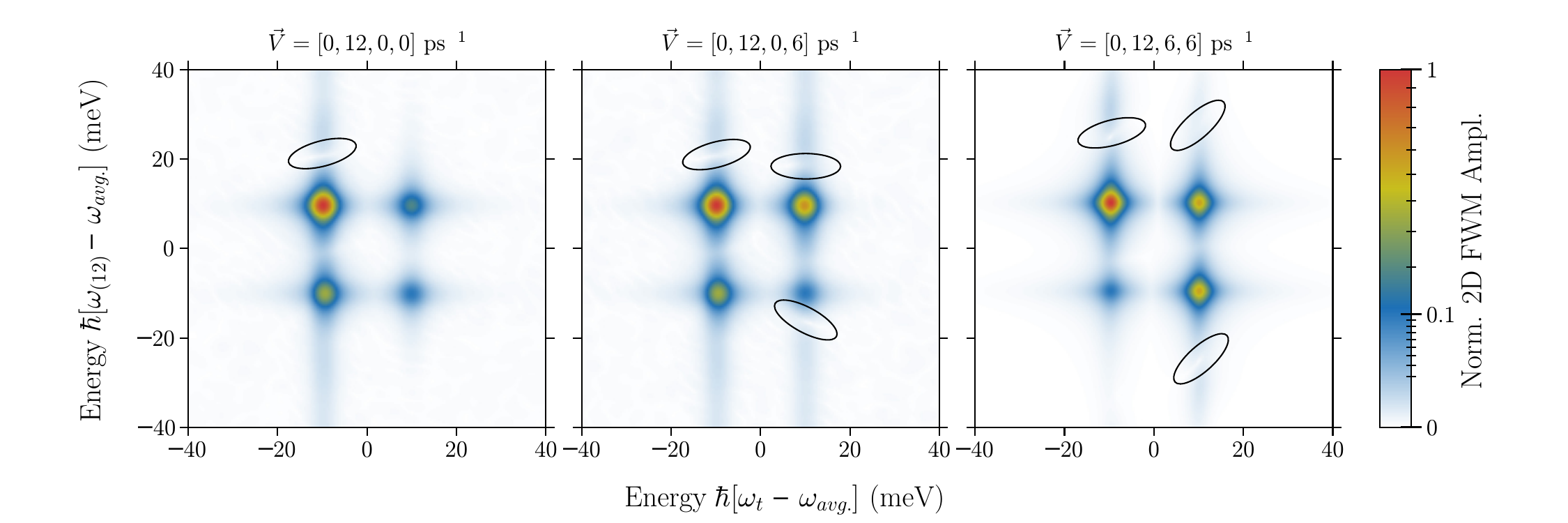}
	\caption{\label{fig:numerics} 2P 2D FWM spectra in which the equations of motion have been numerically evaluated without approximation for a $50$ fs pulse with central carrier frequency, counterpart to the analytical Fig. \ref{fig:harmonics}. Homogeneous limit. $\vec{V}=[V_{011},V_{021},V_{012},V_{022}]$.}	
	\end{framed}
\end{figure}

From Fig. \ref{fig:numerics} we can identify similar behaviours to the ultra-short pulse regime. Local-fields still retain their unique peak associations (mimicking Fig. \ref{fig:harmonics}), however, their effects are not as isolated. The local-fields now introduce variations in intensity of their neighbouring peaks, and higher harmonic features which were once prominent in the ultra-short pulse regime are now reduced to a smearing effect in the coherence spectrum. They are distinguished more clearly by their spectral interference which lead to minima (circled).  

Our choice of pulse areas stem from the need to be well within the weak excitation regime, as pulse areas greater than $\pi$ will result in Rabi oscillations of the system \cite{Scully1997-qo}. This also means that, based on our local-field parameterisations, the produced EIS results in $\sim 0-8$ meV of spectral shift, which is within the range produced by other gated TMDC experiments \cite{Sidler2017-fp,Chernikov2015-et}.

We have treated the dipole matrix elements $\pmb{\mu}_{0s}$ as symmetric scalar constants, because while they are certainly different in exciton-trion systems, they obfuscate the effect of local-fields while providing no new information as established in Sec. \ref{sec:weaklocal}. 

\begin{table}[htbp]
    \centering
    \begin{tabular}{lccc}
        \toprule
        \textbf{Parameter} & \textbf{Variable} & \textbf{Value} & \textbf{Energy conversion (meV)}\\
        \midrule
        Energy splitting & $\omega_{12}$ & $30$ rad$/$ps & $19.74$ \\
        \addlinespace
        Decoherence rate & $\beta_{0s}$ & $3-5$ ps$^{-1}$ & $3.95-6.58$ \\
        \addlinespace
        Distributional standard deviation & $\sigma_{s}$ & $3-5$ ps$^{-1}$ & $4.65-7.75$ \\
        \addlinespace
        Dipole matrix magnitudes & $\lvert\pmb{\mu}_{0s}\rvert$ & $1$ & -- \\
        \addlinespace
        Pulse area & $\theta_{0s(1)}$ & $0.1\pi$ & -- \\
        \addlinespace
        Pulse area & $\theta_{0s(2)} $ & $2\theta_{0s(1)}$ & -- \\
        \midrule[\heavyrulewidth]
        Carrier frequency & $\omega_\text{laser}$ & $2000$ rad$/$ps & $1316.42$ \\
        \addlinespace
        Pulse duration (FWHM) & $\tau_\text{pulse}$ & $50$ fs & -- \\
        \addlinespace
        Population relaxation rate & $\Gamma_s$ & $0.1$ ps$^{-1}$ & $0.13$ \\
        \addlinespace
        Trion-exciton decoherence rate & $\beta_{12}$ & $6$ ps$^{-1}$ & $7.90$\\
        \bottomrule
    \end{tabular}
    \caption{Simulation parameters utilised for the 2D FWM response, derived from typical values for monolayer transition-metal dichalcogenides. The lower section details supplementary simulation parameters for the numerical FWM model, including laser pulse characteristics and previously unspecified phenomenological rates. Numerically, parameters were selected from the lower end of values found in the upper section, excluding inhomogeneous broadening.}
    \label{tab:fwm_parameters}
\end{table}

Note: To reduce Lorentzian star-shaped broadening, all simulations have also been post-processed with a Hanning window as can be found in the standard numpy python library \cite{Harris2020-numpy}.

\section{Correlated inhomogeneity}
\label{app:c}
\begin{figure}[htbp!]
	\begin{framed}
	\centering
	\includegraphics[width=\linewidth]{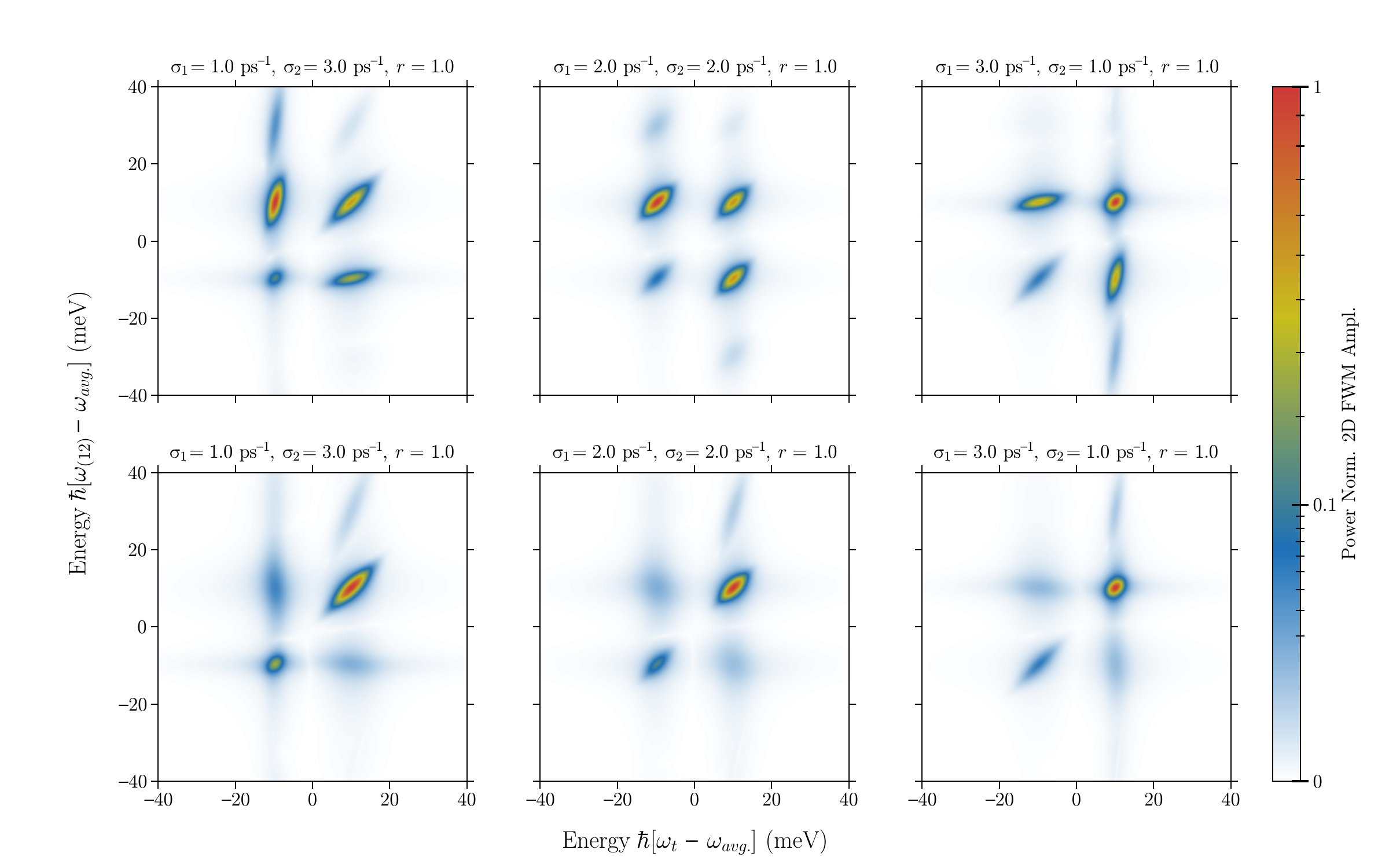}
	\caption{\label{fig:harminhomcorr} 2P 2D FWM spectra for the exemplar local-field strengths $\vec{V}=[0,12,6,6]$ ps$^{-1}$, in which the standard deviations governing the distribution of energy levels are swept from a range of low visibility to high visibility, and where correlation effects ($r\neq 0$) are also included. $\vec{V}=[V_{011},V_{021},V_{012},V_{022}]$.}	
	\end{framed}
\end{figure}

Here we briefly highlight the effects of correlated distributions on the inhomogeneous broadening effects of the 2D FWM spectra.  In Fig. \ref{fig:harminhomcorr} we parameter sweep the standard deviations of each distribution for two cases: in the upper half of the figure; fully correlated distributions, in the lower half; fully anti-correlated distributions. For correlated distributions we obtain that off-diagonal peaks broaden in the diagonal direction, while for anti-correlated distributions, their intensity is instead suppressed. This is an expected result from the OBE \cite{Siemens2010}.

However, satellite features exhibit more interesting structural changes with both kinds of correlation. When fully anti-correlated, off-diagonal satellites exhibit no obvious changes (relative to their uncorrelated counterparts seen in Fig. \ref{fig:harminhom}) while on-diagonal satellites intensify. Conversely, when fully correlated, off-diagonal satellites do exhibit an elongation mimicking their neighbours in addition to intensifying. The coupled nature of these peaks in response to inhomogeneity then suggests another property that may distinguish local-field fingerprints in high quality samples.

\section{Local-field null test for selective excitations}
\begin{figure}[htbp!]
	\begin{framed}
	\centering
	\includegraphics[width=0.7\linewidth]{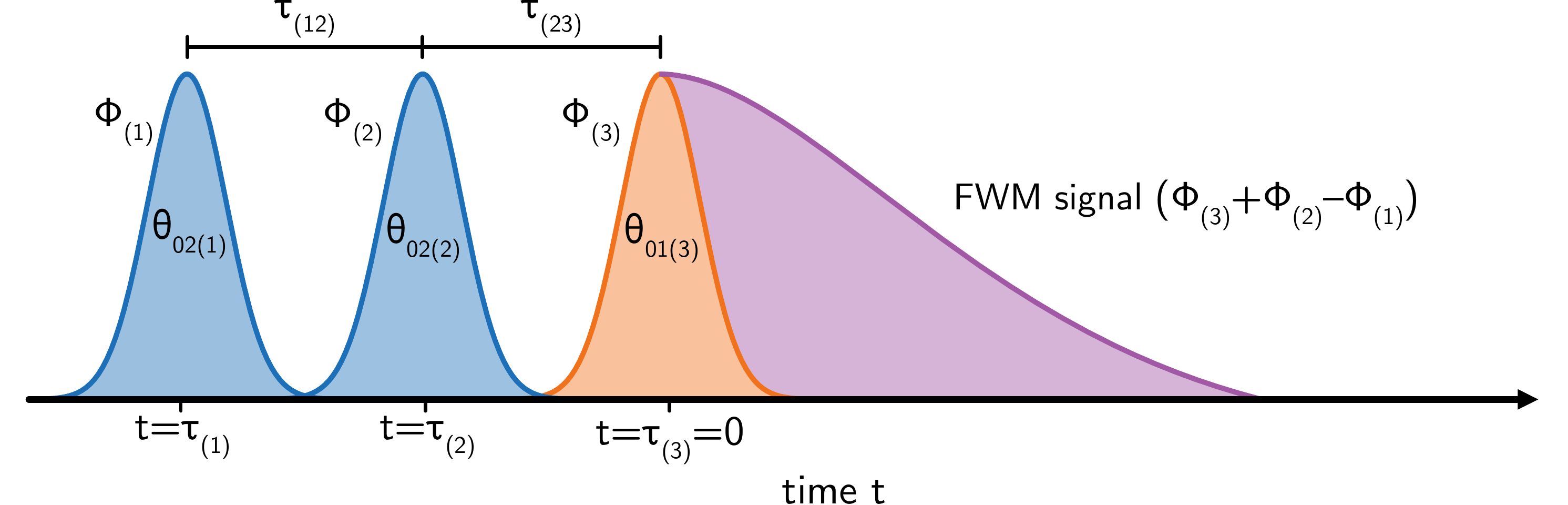}
	\caption{\label{fig:selscheme} Scheme of the 3P FWM scheme where the FWM signal is retrieved after selective excitation by three pulses of pulse areas $\theta_{0s(j)}$ and phase $\phi_{(j)}$.}
	\end{framed}
\end{figure}

If one can experimentally isolate a transition, described theoretically by setting at least one of the pulse areas during the $j$-th pulse, $\theta_{0s(j)}=0$, and uses the three-pulse scheme outlined in Fig. \ref{fig:selscheme}, where a transition is selectively driven followed by the driving of another, we obtain a quirk in the FWM signal of this system which results from the shared ground state.

\begin{figure}[htbp!]
	\begin{framed}
	\centering
	\includegraphics[width=0.7\linewidth]{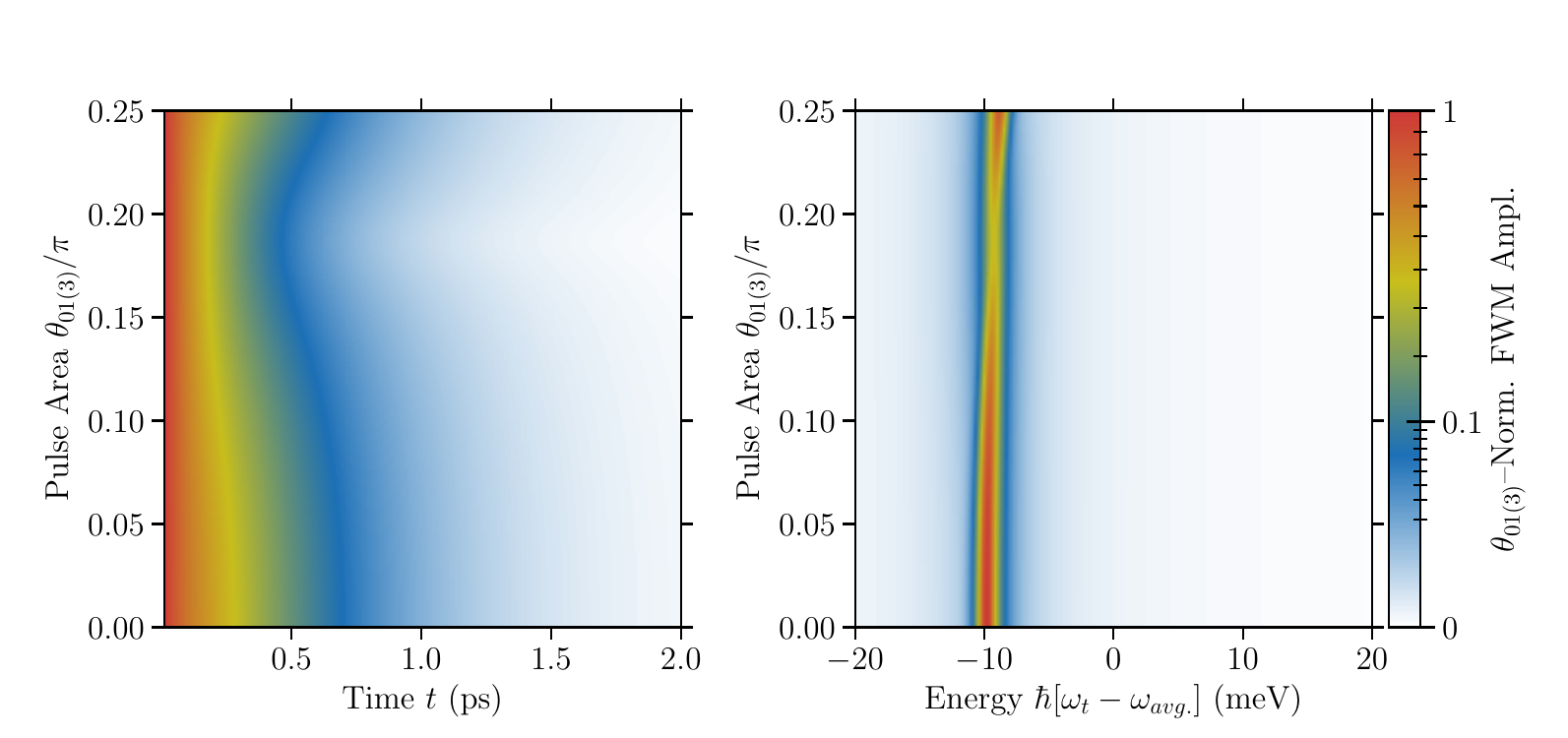}
	\caption{\label{fig:pascanning} Pulse-area normalised FWM signal for the pulsed excitation procedure outlined in Fig. \ref{fig:selscheme}. $V_{011}=12$ ps$^{-1}$, $V_{021}=1$ ps$^{-1}$.}
	\end{framed}
\end{figure}

In this procedure, the shared ground state results in the occupation $n_1$, inheriting the phase-dependency of $n_2$ which is generated by the phase-difference between the first two pulses. As a result, the different occupations produce competing local-fields which lead to the formation of a signal minimum. In this context it is only possible to see this behaviour if: $\lvert V_{011}\rvert\gg\lvert V_{021}\rvert$, i.e. if the self-local-fields are strong relative to the cross-local-fields. The signal is described by:
\begin{align}
\langle \pmb{P}\rangle^{\text{FWM}} =\pmb{\mu}_{01} \offf{p^{\text{FWM}}_{\text{LF}} J_1\of{\eta}-ip^{\text{FWM}}_{\text{Norm}} \off{J_0\of{\eta} - J_2\of{\eta}} } e^{i\omega_{02|(12)}^{\text{eff}}\tau_{(12)}} e^{\of{-i\omega_{01|t}^{\text{eff}} - \beta_{01|t}}t}, 
\end{align}
where:
\begin{subequations}
\begin{align}
p^{\text{FWM}}_{\text{Norm}} = \frac{1}{2^3} \sin\of{ \theta_{01(3)} }\sin \of{\theta_{02(2)}} \sin\of{ \theta_{02(1)}}e^{-\beta_{02|(12)}\tau_{(12)}},\\
p^{\text{FWM}}_{\text{LF}} = \frac{1}{2^2} \sin\of{\theta_{01(3)}} \off{1 + \cos\of{\theta_{02(2)}}\cos\of{\theta_{02(1)}}}, 
\end{align}
\end{subequations}
and:
\begin{align}
\eta = \frac{1}{2}t \sin\of{\theta_{02(2)}} \sin\of{\theta_{02(1)}}\off{ V_{021} - \sin^2 \of{\frac{\theta_{01(3)}}{2}} V_{011} } e^{-\beta_{02|(12)}\tau_{(12)}}.
\end{align}
We find that the argument $\eta$ of the Bessel functions $J_n$ depends on the difference between $V_{21}$ and $V_{11}$. It can be analytically shown that the magnitude of the polarisation is strictly larger when:
\begin{align}
V_{021} \neq \sin^2 \of{\frac{\theta_{01(3)}}{2}} V_{011}, 
\end{align}
As we can see from Fig. \ref{fig:pascanning}, this creates a noticeable dip in the pulse-area-normalised FWM amplitude. This scenario allows one to search for any signal dimming with increasing pulse intensity giving yet another local-field fingerprint.

\newpage
\section{Solution to the ultrashort pulse equation}

\label{app:d}
Here we provide the solution to Eq. \eqref{eq:unitary} for the V-system. Before proceeding, for clarity, the equations are best expressed in terms of a net pulse area:
\begin{align}
	\theta_{(j)}^2 &:= \theta_{02(j)}^2+\theta_{01(j)}^2
\end{align}

We give the solution in terms of the density matrix elements directly before and after the pulse, organising their contributions by origin within the matrix in order of coherences and occupations:
\begin{subequations}
	\begin{align}
		&\theta_{(j)}^2 p_{[01(j),+]} = \theta_{01(j)}\sin^2\of{\frac{\theta_{(j)}}{2}}\off{\theta_{01(j)}p_{[01(j),-]}^*+\theta_{02(j)}p_{[02(j),-]}^*}e^{2i\phi_{(j)}}\nonumber\\
		&-2\theta_{01(j)}\theta_{02(j)}\sin^2\of{\frac{\theta_{(j)}}{4}}\off{\cos\of{\frac{\theta_{(j)}}{2}}p_{[02(j),-]}-\frac{i\theta_{01(j)}}{\theta_{(j)}}\sin\of{\frac{\theta_{(j)}}{2}}e^{i\phi_{(j)}}p_{[12(j),-]}}\nonumber\\
		&+\off{\theta_{02(j)}^2+\theta_{01(j)}^2\cos\of{\frac{\theta_{(j)}}{2}}}\off{\cos\of{\frac{\theta_{(j)}}{2}}p_{[01(j),-]}-\frac{i\theta_{02(j)}}{\theta_{(j)}}\sin\of{\frac{\theta_{(j)}}{2}}e^{i\phi_{(j)}}p_{[12(j),-]}^*}\nonumber\\
		&-\frac{i\theta_{01(j)}}{\theta_{(j)}}e^{i\phi_{(j)}}\sin\of{\frac{\theta_{(j)}}{2}}\left\{n_{[1(j),-]}\off{\of{\theta_{(j)}^2+\theta_{01(j)}^2}\cos\of{\frac{\theta_{(j)}}{2}}+\theta_{02(j)}^2}\right.\nonumber\\
		&\left.+n_{[2(j),-]}\off{\theta_{(j)}^2\cos\of{\frac{\theta_{(j)}}{2}}-2\theta_{02(j)}^2\sin^2\of{\frac{\theta_{(j)}}{4}}}-\theta_{(j)}^2\cos\of{\frac{\theta_{(j)}}{2}}\right\},
	\end{align}
	\begin{align}
		&\theta_{(j)}^2 p_{[02(j),+]} = \theta_{02(j)}\sin^2\of{\frac{\theta_{(j)}}{2}}\off{\theta_{01(j)}p_{[01(j),-]}^*+\theta_{02(j)}p_{[02(j),-]}^*}e^{2i\phi_{(j)}}\nonumber\\
		&-2\theta_{01(j)}\theta_{02(j)}\sin^2\of{\frac{\theta_{(j)}}{4}}\off{\cos\of{\frac{\theta_{(j)}}{2}}p_{[01(j),-]}-\frac{i\theta_{02(j)}}{\theta_{(j)}}\sin\of{\frac{\theta_{(j)}}{2}}e^{i\phi_{(j)}}p_{[12(j),-]}^*}\nonumber\\
		&+\off{\theta_{01(j)}^2+\theta_{02(j)}^2\cos\of{\frac{\theta_{(j)}}{2}}}\off{\cos\of{\frac{\theta_{(j)}}{2}}p_{[02(j),-]}-\frac{i\theta_{01(j)}}{\theta_{(j)}}\sin\of{\frac{\theta_{(j)}}{2}}e^{i\phi_{(j)}}p_{[12(j),-]}}\nonumber\\
		&-\frac{i\theta_{02(j)}}{\theta_{(j)}}e^{i\phi_{(j)}}\sin\of{\frac{\theta_{(j)}}{2}}\left\{n_{[2(j),-]}\off{\of{\theta_{(j)}^2+\theta_{02(j)}^2}\cos\of{\frac{\theta_{(j)}}{2}}+\theta_{01(j)}^2}\right.\nonumber\\
		&\left.+n_{[1(j),-]}\off{\theta_{(j)}^2\cos\of{\frac{\theta_{(j)}}{2}}-2\theta_{01(j)}^2\sin^2\of{\frac{\theta_{(j)}}{4}}}-\theta_{(j)}^2\cos\of{\frac{\theta_{(j)}}{2}}\right\},
	    \end{align}
    	\begin{align}
		&\theta_{(j)}^3p_{[12(j),+]}=i\sin\of{\frac{\theta_{(j)}}{2}}\left\{-\theta_{01(j)}\off{\theta_{01(j)}^2+\theta_{02(j)}^2\cos\of{\frac{\theta_{(j)}}{2}}}e^{-i\phi_{(j)}}p_{[02(j),-]}\right.\nonumber\\
		&+\theta_{02(j)}\theta_{01(j)}^{2}\off{1-\cos\of{\frac{\theta_{(j)}}{2}}}e^{-i\phi_{(j)}}p_{[01(j),-]}\nonumber\\
		&+\left.\theta_{02(j)}\off{\theta_{02(j)}^2+\theta_{01(j)}^2\cos\of{\frac{\theta_{(j)}}{2}}}e^{i\phi_{(j)}}p_{[01(j),-]}^*+\theta_{02(j)}^2\theta_{01(j)}\off{\cos\of{\frac{\theta_{(j)}}{2}}-1}e^{i\phi_{(j)}}p_{[02(j),-]}^*\right\}\nonumber\\
		&+\frac{1}{2\theta_{(j)}}\left\{\off{3\theta_{02(j)}^2\theta_{01(j)}^2+2\theta_{02(j)}^4\cos\of{\frac{\theta_{(j)}}{2}}+2\theta_{01(j)}^4\cos\of{\frac{\theta_{(j)}}{2}}+\theta_{02(j)}^2\theta_{01(j)}^2\cos\of{\theta_{(j)}}}p_{[12(j),-]}\right.\nonumber\\
		&+\left.\off{3\theta_{02(j)}^2\theta_{01(j)}^2-4\theta_{02(j)}^2\theta_{01(j)}^2\cos\of{\frac{\theta_{(j)}}{2}}+\theta_{02(j)}^2\theta_{01(j)}^2\cos\of{\theta_{(j)}}}p_{[12(j),-]}^*\right\}\nonumber\\
		&+\frac{\theta_{02(j)}\theta_{01(j)}}{2\theta_{(j)}}\left[n_{[1(j),-]}\sin^2\of{\frac{\theta_{(j)}}{4}}\offf{-4\theta_{01(j)}^2\off{1+2\cos\of{\frac{\theta_{(j)}}{2}}}-4\theta_{02(j)}^2\off{2+\cos\of{\frac{\theta_{(j)}}{2}}}}\right.\nonumber\\
		&+n_{[2(j),-]}\sin^2\of{\frac{\theta_{(j)}}{4}}\offf{-4\theta_{01(j)}^2\off{2+\cos\of{\frac{\theta_{(j)}}{2}}}-4\theta_{02(j)}^2\off{1+2\cos\of{\frac{\theta_{(j)}}{2}}}}\nonumber\\
		&+\left.2\theta_{(j)}^2\sin^2\of{\frac{\theta_{(j)}}{2}}\right].
	\end{align}
	\begin{align}
		&\theta_{(j)}^4n_{[1(j),+]} = -4\theta_{02(j)}\theta_{01(j)}\off{\theta_{02(j)}^2+\theta_{01(j)}^2\cos\of{\frac{\theta_{(j)}}{2}}}\sin^2\of{\frac{\theta_{(j)}}{4}}\Re\of{p_{[12(j),-]}}\nonumber\\
		&+2\theta_{01(j)}\theta_{(j)}\off{\theta_{02(j)}^2+\theta_{01(j)}^2\cos\of{\frac{\theta_{(j)}}{2}}}\sin\of{\frac{\theta_{(j)}}{2}}\Im\of{e^{-i\phi_{(j)}}p_{[01(j),-]}}\nonumber\\
		&-4\theta_{02(j)}\theta_{01(j)}^2\theta_{(j)}\sin^2\of{\frac{\theta_{(j)}}{4}}\sin\of{\frac{\theta_{(j)}}{2}}\Im\of{e^{-i\phi_{(j)}}p_{[02(j),-]}}\nonumber\\
		&+\offf{\theta_{02(j)}^4+\theta_{01(j)}^4\cos\of{\theta_{(j)}}+\theta_{02(j)}^2\theta_{01(j)}^2\off{2\cos\of{\frac{\theta_{(j)}}{2}}-\sin^2\of{\frac{\theta_{(j)}}{2}}}}n_{[1(j),-]}\nonumber\\
		&-2\offf{\theta_{01(j)}^2\sin^2\of{\frac{\theta_{(j)}}{4}}\off{\of{2\theta_{02(j)}^2+\theta_{01(j)}^2}\cos\of{\frac{\theta_{(j)}}{2}}+\theta_{01(j)}^2}}n_{[2(j),-]}\nonumber\\
		&+\theta_{01(j)}^2\theta_{(j)}^2\sin^2\of{\frac{\theta_{(j)}}{2}},
	\end{align}
	\begin{align}
		&\theta_{(j)}^4n_{[2(j),+]} = -4\theta_{02(j)}\theta_{01(j)}\off{\theta_{01(j)}^2+\theta_{02(j)}^2\cos\of{\frac{\theta_{(j)}}{2}}}\sin^2\of{\frac{\theta_{(j)}}{4}}\Re\of{p_{[12(j),-]}}\nonumber\\
		&+2\theta_{02(j)}\theta_{(j)}\off{\theta_{01(j)}^2+\theta_{02(j)}^2\cos\of{\frac{\theta_{(j)}}{2}}}\sin\of{\frac{\theta_{(j)}}{2}}\Im\of{e^{-i\phi_{(j)}}p_{[02(j),-]}}\nonumber\\
		&-4\theta_{01(j)}\theta_{02(j)}^2\theta_{(j)}\sin^2\of{\frac{\theta_{(j)}}{4}}\sin\of{\frac{\theta_{(j)}}{2}}\Im\of{e^{-i\phi_{(j)}}p_{[01(j),-]}}\nonumber\\
		&+\off{\theta_{01(j)}^4+\theta_{02(j)}^4\cos\of{\theta_{(j)}}+\theta_{01(j)}^2\theta_{02(j)}^2\of{2\cos\of{\frac{\theta_{(j)}}{2}}-\sin^2\of{\frac{\theta_{(j)}}{2}}}}n_{[2(j),-]}\nonumber\\
		&-2\offf{\theta_{02(j)}^2\sin^2\of{\frac{\theta_{(j)}}{4}}\off{\of{2\theta_{01(j)}^2+\theta_{02(j)}^2}\cos\of{\frac{\theta_{(j)}}{2}}+\theta_{02(j)}^2}}n_{[1(j),-]}\nonumber\\
		&+\theta_{02(j)}^2\theta_{(j)}^2\sin^2\of{\frac{\theta_{(j)}}{2}},
	\end{align}
\end{subequations}

\end{document}